\newif\ifcernpreprint
\cernpreprinttrue   

\ifcernpreprint
  \documentclass[manyauthors,nocleardouble,AMBER]{cernphprep}
\else
  \documentclass[aps,prl,reprint,tightenlines,linenumbers,superscriptaddress,floatfix]{revtex4-2}
\fi
\usepackage{enumitem}
\usepackage{mathtools}
\usepackage{amssymb}
\usepackage{amsmath}
\usepackage{dcolumn}
\usepackage[dvipsnames]{xcolor}

\usepackage{xspace}
\usepackage[utf8]{inputenc}

\usepackage{bm}		
\usepackage{appendix}
\usepackage{upgreek}
\usepackage{longtable}
\usepackage{footmisc}
\usepackage{multirow}
\usepackage{lineno}

\usepackage{xr-hyper}
\makeatletter
\newcommand*{\addFileDependency}[1]{
    \typeout{(#1)}
    \@addtofilelist{#1}
    \IfFileExists{#1}{}{\typeout{No file #1.}}
}\makeatother
\newcommand*{\myexternaldocument}[1]{%
    \externaldocument{#1}%
    \addFileDependency{#1.tex}%
    \addFileDependency{#1.aux}%
}

\myexternaldocument{SM}
\usepackage{arydshln}

\usepackage[colorlinks=true,linkcolor=black,citecolor=blue,urlcolor=black,pdftex]{hyperref}

\usepackage{cleveref}
\crefname{figure}{Fig.}{Figs.}
\crefname{table}{Tab.}{Tabs.}
\crefname{section}{Sec.}{Secs.}
\crefname{chapter}{Chap.}{Chaps.}
\crefname{equation}{Eq.}{Eqs.}
\Crefname{equation}{Equation}{Equations}
\Crefname{figure}{Figure}{Figures}
\Crefname{tabular}{Table}{Tables}
\Crefname{chapter}{Chapter}{Chapters}

\pdfoutput=1    

\ifcernpreprint

  \newenvironment{onecolumngrid}{}{}
  \newenvironment{twocolumngrid}{}{}
\fi

\newcommand{\pbar}{\bar{\rm p}}
\newcommand{\pbart}{$\pbar$\xspace}

\newcommand{\pt}{p_{\rm T}}
\newcommand{\ptj}{p_{{\rm T},j}}
\newcommand{\K}{{\rm K}}
\newcommand{\KS}{{\rm K^0_S}}
\newcommand{\p}{{\rm p}}

\newcommand*{\GeVc}{\,\ensuremath{\text{GeV}/c}\xspace}

\makeatletter
\DeclareRobustCommand*\uell{\mathpalette\@uell\relax}
\newcommand*\@uell[2]{
  \setbox0=\hbox{$#1\ell$}
  \setbox1=\hbox{\rotatebox{10}{$#1\ell$}}
  \dimen0=\wd0 \advance\dimen0 by -\wd1 \divide\dimen0 by 2
  \mathord{\lower 0.1ex \hbox{\kern\dimen0\unhbox1\kern\dimen0}}
}

\begin{document}

\ifcernpreprint
  \begin{titlepage}
  \PHnumber{2026-316}
  \PHdate{28 November 2026}
\else
  \preprint{CERN-PH-EP-2026-316}
\fi

\title{Measurement of the antiproton yields from 190~GeV/\textit{c} proton collisions in a liquid $^4$He target  with the AMBER experiment}  

\ifcernpreprint
\Collaboration{The AMBER Collaboration\footnote{See Appendix A for the list of collaboration members}}

\fi

\begin{abstract}
We report a measurement of the double-differential prompt antiproton yields in p\,--\,$^4$He collisions at a beam momentum of 190~GeV/$c$ (\(\sqrt{s}=18.9\)~GeV), performed with the AMBER spectrometer at the CERN SPS M2 beam line. The measurement covers antiprotons with laboratory momenta between 13~and~60~\GeVc and transverse momenta between 0~and~2.5~\GeVc. Beam protons are tagged with differential Cherenkov counters (CEDARs), while final-state hadrons are identified with a RICH detector using a data-driven particle identification response matrix. The spectra are corrected for acceptance, contamination, trigger effects, and inelastic-event normalization using a \textsc{Geant4}-based simulation of the full experimental setup and \textsc{Pythia~8}, \textsc{Epos-LHC}, and \textsc{QGSJETII-04} as inelastic interaction models. The results provide new input for calculations of the secondary cosmic-ray antiproton flux and constrain hadron interaction models used in indirect dark matter searches.
\end{abstract}

\ifcernpreprint
\vspace{3cm}
\centering
(prepared for submission to PRL)
   \end{titlepage}
\else
    \collaboration{The AMBER Collaboration  -- to be submitted to PRL}
    \maketitle
\fi



\textit{Introduction ---}
Cosmic-ray antiprotons are a sensitive probe of antimatter production in the Galaxy and may provide indirect signatures of dark matter annihilation or decay ~\cite{Cirelli_2011,Conrad2017}. Precision measurements by PAMELA and AMS-02 have greatly reduced the experimental uncertainties  on the galactic antiproton flux ~\cite{PAMELA:2010kea,AMS:2016oqu}. However, the interpretation of these high-quality data in terms of exotic sources of antimatter is limited by the accuracy of the prediction of the antiproton flux from cosmic-ray interactions \cite{Cui_2018,boudud_2020,hersig_2020,lu_2024}.

Cosmic-ray antiprotons are predominantly secondary particles produced in collisions between the most abundant primary cosmic-ray species, protons and helium nuclei, and the interstellar medium, which consists mainly of hydrogen and helium. The dominant production channels are therefore through p\,--\,H, p\,--\,He, He\,--\,H, and He\,--\,He interactions~\cite{Korsmeier:2018gcy,Kachelriess_2015,Winkler_2017,Moskalenko_2002}. Predictions of the antiproton flux observed near Earth depend both on the modeling of cosmic-ray propagation through the Galaxy and on the antiproton production yields in these interactions. While the cosmic-ray propagation is studied by observing the flux of the different cosmic-ray species, the \pbart yields can only be estimated from accelerator-based experiments.

For the p\,--\,H channel, dedicated measurements, most notably from  NA61/SHINE~\cite{NA61SHINE:2017fne},  have provided important constraints on antiproton production cross sections at intermediate energies. By contrast, nuclear channels involving helium remain sparsely measured and constitute one of the leading sources of systematic uncertainty in the total antiproton source term~\cite{Korsmeier:2018gcy,Kachelriess_2015,Winkler_2017,Moskalenko_2002}.
Existing p\,--\,$^4\textrm{He}$ measurements from LHCb fixed target SMOG~\cite{LHCb:2018ygc} provide essential constraints at high beam momentum,  6.5~TeV/\textit{c}. Additional data at lower momenta, of order 100~GeV/\textit{c}, are nevertheless required to cover the phase space most relevant to antiprotons observed by AMS-02 \cite{MAURIN20261}.

In 2023, the AMBER (NA66) fixed target experiment at CERN  collected data on p\,--\,He interactions with proton-beam momenta of 60, 80, 160, 190, and 250 \GeVc. In 2024, AMBER also collected data using liquid hydrogen and liquid deuterium targets with proton-beam momenta of 80, 160, and 250 \GeVc.

In this Letter, the first in a series reporting AMBER results on  antiproton-production yields,
we present a measurement of the double-differential prompt antiproton production yields in p\,--\,$^4$He collisions at a beam momentum of 190 \GeVc, corresponding to \(\sqrt{s}=18.9\)~GeV. The measurement covers prompt antiprotons with laboratory momenta $13 < p < 60$ \GeVc and transverse momenta with respect to the beam direction \(0<\pt<2.5\) \GeVc, providing new input for hadronic-interaction models used in calculations of the cosmic-ray antiproton flux.

\textit{Experimental Apparatus ---}
The measurement was performed with the AMBER fixed-target spectrometer at the CERN SPS M2 beamline. The experimental apparatus was largely inherited from the COMPASS experiment ~\cite{COMPASS:2007rjf, COMPASS:2014cka}. Beyond providing detector hardware, the substantial overlap between the COMPASS and AMBER collaborations ensured continuity in the operation of the spectrometer, detector-performance assessment, and analysis methods. As a result, the measurement benefited from the long-standing experience accumulated within COMPASS.


The beam used in this measurement was a secondary hadron beam produced by interactions between primary SPS protons and a beryllium target. At a momentum of 190 \GeVc, the positive hadron beam consists mainly of protons, pions, and kaons, with relative fractions of approximately 75:24:1. For the measurements reported here, the beam had an intensity of about $2\times10^5$ particles per 4.8~s spill, with a momentum spread of 1\%. At the helium target position, the transverse beam profile had RMS width of 5~mm~\cite{COMPASS:2014cka}.


The protons in the hadron beam have been identified using two  Cherenkov detectors, CEDARs~\cite{COMPASS:2014cka,Bovet:1982xf},  placed upstream of the  AMBER apparatus.
The two CEDARs combined provide a proton-identification efficiency of about 94\% and pion/kaon contamination of less than 0.1\%.

A telescope of silicon strip sensors and scintillating fiber trackers was arranged in front of the target 
to accurately measure the position and direction of incident beam particles.
The target consists of a well-insulated cylindrical epoxy vessel filled with liquid $^{4}\mathrm{He}$. The vessel is  approximately $140~\mathrm{cm}$ long and has a radius of $3.6~\mathrm{cm}$, with transverse dimensions much larger than the beam size. The total amount of material corresponds to 0.246 nuclear interaction lengths.


Charged hadrons produced in the target enter a 50~m long magnetic spectrometer~\cite{COMPASS:2007rjf, COMPASS:2014cka}  with an angular acceptance of about $\pm$180~mrad. Approximately 200 tracking detector planes arranged around two dipole magnets enable the reconstruction of charged-particle trajectories and the measurement of their momenta with a precision better than 1\%.

Particles traversing the spectrometer are identified using the Ring-Imaging Cherenkov (RICH) detector, located about 6~m downstream of the target, after the first dipole magnet. The detector covers a large area of about $3 \times 4.5$~m$^2$.
Cherenkov photons produced in its large volume, filled with C$_4$F$_{10}$  radiator gas, are reflected by mirrors onto photon-detector planes, where PMTs and gaseous photon detectors are used to reconstruct the characteristic Cherenkov rings~\cite{Abbon:2011zza, DallaTorre:2020omk}. The Cherenkov thresholds in the RICH detector are approximately 2.5, 9, and 18 \GeVc for pions, kaons, and protons, respectively.

The data were recorded using the trigger-based data acquisition system inherited from COMPASS. The physics trigger was designed to accept beam particles compatible with the target acceptance while rejecting non-interacting beam particles and small-angle elastic events. 

A beam trigger signal (BT) was formed by the coincidence of two scintillating-fiber planes located about 7.5~m upstream of the target. Non-interacting beam particles were rejected by coincidence between two beam-killer scintillator disks (BK), each with a diameter of 3.5~cm, positioned approximately 25~m and 32~m downstream of the target. 
The BK coincidence also vetoed a fraction of elastic and inelastic interactions in which the leading outgoing particle has momentum very close to the incoming beam particle, both in direction and magnitude.
Beam halo particles were suppressed by an upstream veto system composed of three scintillator hodoscopes. The resulting  physics trigger condition was therefore ${\rm BT}\,\&\,\overline{\rm BK}\,\&\,\overline{\rm VETO}$.

\textit{Data analysis ---}
The analysis determines the antiproton yield produced in inelastic
p\,--\,$^4$He interactions in the target. The number of antiprotons,
differential in the laboratory momentum \(p\) and transverse momentum
\(\pt\), is normalized to the total number of inelastic interactions,
\(N_{\mathrm{inel}}\). We therefore define the normalized
double-differential yield as
\begin{equation}
Y_{ij}
\equiv
Y(p_i,\ptj)
=
\frac{1}{\Delta p_i\,\Delta \ptj}
\frac{N^{\pbar}_{ij}}{N_{\mathrm{inel}}},
\label{eq:yield_master}
\end{equation}
where \(N^{\pbar}_{ij}\) denotes the number of antiprotons in the
kinematic bin \((p_i,\ptj)\). The corresponding double-differential
production cross section can be obtained by multiplying the normalized
yield by the total inelastic p --$^4$He cross section
\cite{PhysRevD.23.1895,Kumar:2026mlp}.

Only data satisfying  stability and data-quality
requirements are included in the analysis. Detector and reconstruction
stability is monitored using tracking, vertex, and RICH observables,
together with trigger rates and CEDAR multiplicities. The reconstructed
masses and yields of \(\KS\), \(\Lambda\), and \(\bar\Lambda\) candidates
provide additional checks of the reconstruction quality.

Selected events are required to satisfy the physics trigger, to contain
a proton tag in both CEDAR counters, and to include a well-reconstructed
beam track compatible with
a
 target fiducial volume, defined as a $120~\mathrm{cm}$  long cylinder of radius  $1.4~\mathrm{cm}$, centered on the physical target volume. 
The primary vertex is reconstructed by searching for the intersection
of the beam track with one or more spectrometer tracks. The reconstructed
vertex is required to lie within the target fiducial volume and to have
at least two outgoing tracks.

Monte Carlo studies showed that reconstructed vertices with only one
outgoing track, hereafter referred to as one-prong vertices, originate
either from p--$^4$He elastic interactions or from inelastic interactions
in which all but one of the final-state particles are neutral, too soft
to be reconstructed, or outside the spectrometer acceptance. Rejecting
one-prong vertices therefore strongly suppresses the elastic component
and yields a sample of genuine inelastic interactions with a purity of
approximately \(95\%\). The remaining contamination is mainly due to
reconstruction artifacts, e.g., events in which the beam proton interacts upstream of the target and produces a nearly collinear
secondary particle that subsequently interacts within the liquid-helium
volume.

After all event-selection requirements are applied, the final sample
contains approximately \(3\times10^8\) events. The number of selected
inelastic-interaction candidates is denoted by
\(N_{\mathrm{inel}}^{\mathrm{rec}}\). The corresponding corrected number
of inelastic interactions is obtained by accounting for the selection
efficiency and sample contamination:
\begin{equation}
N_{\mathrm{inel}}^{\mathrm{corr}}
=
\frac{
N_{\mathrm{inel}}^{\mathrm{rec}}\,\rho_{\mathrm{in}}
}{
A_{\mathrm{in}}
}
=
\frac{
N_{\mathrm{inel}}^{\mathrm{rec}}
}{
\alpha_{\mathrm{corr}}
},
\label{eq:ninel_corr}
\end{equation}
where \(\rho_{\mathrm{in}}\) is the purity of the selected sample,
\(A_{\mathrm{in}}\) is the overall acceptance and efficiency for
inelastic p--$^4$He interactions, and $\alpha_{\mathrm{corr}} \equiv A_{\mathrm{in}}/\rho_{\mathrm{in}}$.
The quantity \(A_{\mathrm{in}}\) accounts for the trigger response, the
spectrometer angular acceptance of approximately \(\pm180\)~mrad, and
the efficiencies of the event reconstruction and selection criteria.

These quantities are determined using the full AMBER simulation based
on \textsc{Geant4,}~\cite{AGOSTINELLI2003250,geant4_06,geant4_16}. The simulation includes a
realistic beam model, the aligned detector geometry, and data-driven
detector-efficiency maps. The correction factor
\(\alpha_{\mathrm{corr}}\) is evaluated using three models of inelastic
hadronic interactions: \textsc{Pythia~8.315}~\cite{Bierlich:2022pfr},
\textsc{Epos-LHC}~\cite{PhysRevC.92.034906}, and
\textsc{QGSJETII-04}~\cite{PhysRevD.83.014018}. The
\textsc{Epos-LHC} and \textsc{QGSJETII-04} samples are generated through
the \textsc{CRMC} interface~\cite{ulrich_2021_5270381}. Depending on the
interaction model, \(\alpha_{\mathrm{corr}}\) ranges from 0.733 to
0.797. The model dependence of this correction is included in the
systematic uncertainty.

Antiproton candidate tracks are required to originate from the
reconstructed primary vertex, to have negative charge and a
well-reconstructed momentum, to traverse fewer than 10 radiation
lengths of material, and to lie within the RICH acceptance. The selected
tracks are divided into 10 bins of laboratory momentum in the interval
\(13<p<60\)~\GeVc and nine bins of transverse momentum in the interval
\(0<\pt<2.5\)~\GeVc. Because the bin widths in both variables are
substantially larger than the corresponding experimental resolutions,
bin-to-bin migration effects are negligible. After these requirements
are applied, the sample contains approximately \(4\times10^8\) candidate
tracks.

For each track, the reconstruction algorithm combines the measured
momentum with the observed Cherenkov-photon pattern to calculate
likelihoods for four hypotheses: pion, kaon, proton, and background. The
background hypothesis accounts for tracks for which the Cherenkov
response is not compatible with one of the three explicit particle
hypotheses, including tracks below the relevant Cherenkov threshold.

Particle identification is performed using a sequence of
likelihood-ratio requirements that assigns each track to one of four
categories: \(\uppi\), \(\K\), \(\p\), or unknown. The identification can
be direct, when one of the explicit particle hypotheses is preferred,
or veto-based, when the absence of Cherenkov light excludes the lighter
particle hypotheses. In particular, a track is assigned to the proton
hypothesis when the background likelihood is preferred, and its momentum
lies between the kaon and proton Cherenkov thresholds, $9\lesssim p\lesssim18~\GeVc$.
For negatively charged tracks, this criterion provides a veto-based antiproton
identification.

Application of the identification algorithm yields the tagged-particle
counts $N_{ij}^{\uppi}$, $N_{ij}^{\K}$, $N_{ij}^{\pbar}$ and $N_{ij}^{\rm{Unkn}}$, in each \((p,\pt)\) bin. 
These observed counts are affected by finite
identification efficiencies and by misidentification among the
different particle species. The RICH response is described by the
probabilities
\(\varepsilon_{\alpha\rightarrow\beta}\),  for a true
particle of species \(\alpha\) to be assigned to category \(\beta\),
with $\alpha\in\{\uppi,\K,\p\}$, $\beta\in\{\uppi,\K,\p,\mathrm{U}\}$ 
and \(\mathrm{U}\) denoting the unknown category.

The response probabilities are determined directly from data using
two-body decays of \(\upphi\), \(\KS\), \(\Lambda\), and
\(\bar\Lambda\). The latter three particles are reconstructed through
their characteristic two-track neutral vertices, conventionally
referred to as \(V_0\) vertices. These candidates are selected by
requiring the reconstructed momentum to point back to the primary
vertex and the two-track invariant mass to be compatible with the
corresponding particle hypothesis. The decay tracks from the
\(\upphi\) and \(V_0\) samples provide high-purity control samples of
pions, kaons, protons, and antiprotons, from which the RICH response
probabilities are extracted.

The RICH response is evaluated separately for positively and negatively
charged tracks, and no appreciable charge dependence is observed. The
matrix elements \(\varepsilon_{\alpha\rightarrow\beta}\) are determined
as functions of two track parameters evaluated at the RICH entrance:
the momentum \(p^{\mathrm{R}}\) and polar angle
\(\theta^{\mathrm{R}}\). Their momentum dependence is parameterized
using third-order splines over the interval
\(9<p^{\mathrm{R}}<60\)~\GeVc. The angular dependence is evaluated in
three intervals $0<\theta^{\mathrm{R}}\leq10~\mathrm{mrad}$, $10<\theta^{\mathrm{R}}\leq30~\mathrm{mrad}$ and $\
30<\theta^{\mathrm{R}}\leq180~\mathrm{mrad}$.  Fig. \ref{fig:rich_eff} in the Supplemental Material (SM) illustrates the momentum dependence of the \(\varepsilon_{\alpha\rightarrow\beta}\) matrix elements.


The unfolded hadron yields \(N_{ij}^{\alpha,\mathrm{unf}}\) are obtained
from the tagged particle counts using the data-driven response matrices
\(M_{\mathrm{RICH}}(p^{\mathrm{R}},\theta^{\mathrm{R}})\). The unfolding
procedure follows the approach previously employed in COMPASS
analyses~\cite{ADOLPH20171}.

The obtained antiproton yields  \(N_{ij}^{\alpha,\mathrm{unf}}\) require corrections for two additional
effects. The first effect comes from the combined  detector reconstruction and selection
acceptance for prompt antiprotons produced in the true primary
inelastic interaction within the target fiducial volume. This
acceptance is denoted by \(A^{\pbar}_{ij}\) and is obtained from the AMBER-\textsc{Geant4}
Monte Carlo simulation as
\begin{equation}
A^{\pbar}_{ij}
=
\frac{
N_{ij}^{\pbar,\mathrm{rec}}
}{
N_{ij}^{\pbar,\mathrm{true}}
},
\label{eq:acc_def}
\end{equation}
where \(N_{ij}^{\pbar,\mathrm{true}}\) is the number of prompt
antiprotons produced in primary inelastic p--$^4$He interactions within
the target and in the bin \((p_i,p_{T,j})\). The quantity
\(N_{ij}^{\pbar,\mathrm{rec}}\) is the subset of these antiprotons that
are associated with a well-reconstructed track originating from the
reconstructed primary vertex and that satisfy the analysis selection
criteria.

The second correction accounts for selected antiproton tracks that are
associated with the reconstructed primary vertex but do not originate
from the true primary inelastic interaction. This category includes
events in which the primary vertex is correctly reconstructed but the
associated antiproton originates from a hyperon decay or a secondary
interaction. It also includes events in which the reconstructed
in-target vertex does not correspond to the actual primary interaction,
which instead occurred upstream of the target. These contributions are
collectively referred to as tertiary contamination. The fraction of
such tracks in the selected antiproton sample is denoted by
\(f^{\mathrm{tert}}_{\pbar,ij}\).

The unfolded antiproton yield corrected for acceptance and tertiary
contamination is therefore
\begin{equation}
N_{ij}^{\pbar,\mathrm{corr}}
=
\frac{
N_{ij}^{\pbar,\mathrm{unf}}
\left(1-f^{\mathrm{tert}}_{\pbar,ij}\right)
}{
A^{\pbar}_{ij}
}.
\label{eq:num_corr}
\end{equation}
Both \(A^{\pbar}_{ij}\) and \(f^{\mathrm{tert}}_{\pbar,ij}\) are
determined using the full AMBER \textsc{Geant4} simulation, generated
separately with \textsc{Pythia~8.315}, \textsc{Epos-LHC}, and
\textsc{QGSJETII-04}. The acceptance \(A^{\pbar}_{ij}\) is approximately
uniform, with a typical value of about \(60\%\). The tertiary
contamination decreases with increasing momentum, from approximately
\(13\%\) at low momentum to values compatible with zero at the highest
momenta. The distributions of \(A^{\pbar}_{ij}\) and
\(f^{\mathrm{tert}}_{\pbar,ij}\) are provided in \cref{fig:acc} and \cref{fig:tertiary} of the SM~\cite{supp}.

Substituting the corrected number of antiprotons $N_{ij}^{\pbar,\mathrm{corr}}$ and the number of inelastic-interactions $N_{\mathrm{inel}}^{\mathrm{corr}}$
into \cref{eq:yield_master} gives the final estimator of the normalized
yield.

For each of the three interaction models, the simulation provides a
complete and internally consistent set of event- and track-level
correction factors. Applying these three sets independently results in
three values of \(Y_{ij}\) in each kinematic bin. The central value
is defined as the average of the three model-dependent results.

The statistical uncertainty on \(Y_{ij}\) is obtained by propagating
the counting uncertainty of the raw antiproton sample through the
analysis. It is typically below \(1\%\), except near the boundaries of
the measured phase space. The corresponding relative statistical
uncertainties as functions of \(p\) and \(\pt\) are shown in Fig. \ref{fig:stat_error} of the
SM~\cite{supp}.

Systematic uncertainties dominate the total measurement uncertainty.
Three principal contributions are considered: the uncertainty
associated with particle identification, \(S^{\mathrm{PID}}\); the
dependence of the correction procedure on the interaction model,
\(S^{\mathrm{MC}}\); and the residual dependence on the longitudinal
position of the interaction vertex within the target, \(S^{\mathrm{Z}}\).

The \(S^{\mathrm{PID}}\) contribution is evaluated by sweeping the
likelihood-ratio thresholds used in the particle identification
algorithm around their nominal values. For
each variation, the response probabilities
\(\varepsilon_{\alpha\rightarrow\beta}\) are rederived from data and the
full particle-identification correction is repeated. In each
\((p,\pt)\) bin, half the range spanned by the nominal and two varied
results is assigned as the particle-identification systematic
uncertainty.

The \(S^{\mathrm{MC}}\) contribution is determined from the variation
of the final result among the three interaction models used to derive
the simulation-based corrections. The complete correction procedure is
repeated independently with each set of model-dependent correction
factors, and half the range spanned by the three resulting values of
\(Y_{ij}\) is assigned as \(S^{\mathrm{MC}}_{ij}\).

Closure tests are performed by treating fully reconstructed Monte Carlo
events as pseudo-data and applying the complete correction procedure to
recover the prompt generator-level spectrum. The residual biases
observed in these tests are below the percent level, as also illustrated in \cref{fig:closure} of the SM~\cite{supp}.

As an additional stability test, the target is divided into three
longitudinal regions: upstream, \(-60<z<0\)~cm; middle,
\(0<z<40\)~cm; and downstream, \(40<z<60\)~cm; where $z=0$~cm corresponds to the target center. A complete and
independent analysis is performed in each region, providing separate
event counts, correction factors, and antiproton yields. As a
cross-check, the weighted average of the three regional measurements is
compared with the result obtained using the full target fiducial
volume. The two results are consistent within the expected statisitical uncertainty.

The downstream region is chosen as the reference, since  the
amount of  remaining target material downstream  of the reconstructed
interaction vertex is substantially smaller than in the upstream and
middle regions. The Monte Carlo corrections for the acceptance
\(A^{\pbar}_{ij}\) and particularly for the tertiary contamination
\(f^{\mathrm{tert}}_{\pbar,ij}\) are therefore expected to be less
sensitive to the modeling of secondary interactions.

For each \((p,\pt)\) bin, the absolute differences between the
downstream result and the upstream and middle results are calculated.
The statistical uncertainty contribution to each difference is removed in
quadrature. 
We take the largest of the two contributions as  the target-position systematic uncertainty $S^{\mathrm{Z}}$.


After removal of the statistical component, residual differences among
the three target regions may arise from two sources. The first is the
finite precision or a possible residual bias in the Monte Carlo
determination of the correction parameters. The closure tests indicate
that this contribution is subdominant.

The second source is a more fundamental and unavoidable model
dependence. The correction factors are derived from interaction models
that predict antiproton production, whereas the purpose of the
measurement is precisely to determine that production yield. Because
the models cannot be expected to reproduce the underlying particle
production perfectly, the corrections derived from their predicted
average behavior may also be imperfect. The sensitivity to such
mismodeling increases as the magnitude of the correction grows. This
effect is expected to be most pronounced in the upstream target region,
where the larger amount of downstream material increases the importance
of acceptance losses, secondary interactions, and tertiary
contamination.

The contributions \(S^{\mathrm{MC}}\) and \(S^{\mathrm{Z}}\) probe overlapping
aspects of the model dependence of the correction procedure and are
therefore strongly correlated. They are not added in quadrature, since
doing so would partially double-count the same underlying uncertainty.
Instead, the larger of the two contributions is retained in each
kinematic bin.

\begin{figure}[htb]
    \centering
    \includegraphics[width=0.9\linewidth,page=1]{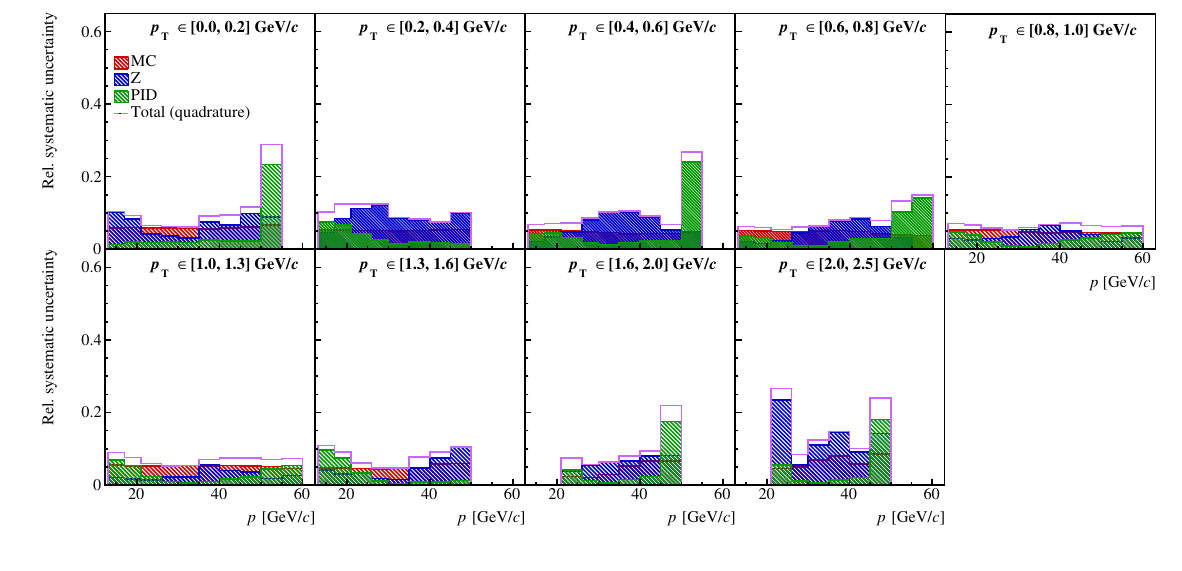}
    \caption{
    Relative systematic uncertainty on the measured antiproton production yields as a function of laboratory momentum \(p\) and transverse momentum \(p_T\). The total uncertainty is the quadrature sum of the contribution from $S^{PID}$ and the largest of the $S^{MC}$ and $S^{Z}$ systematic uncertainties.
    }
    \label{fig:syst_p_pt}
\end{figure}

The relative systematic uncertainties are shown in
\cref{fig:syst_p_pt} as functions of \(p\) and \(\pt\). The
\(S^{\mathrm{PID}}\) contribution is typically at the level of a few
percent and becomes more important at high antiproton momentum, where
particle identification is more challenging. The \(S^{\mathrm{MC}}\) contribution is approximately constant at about 5\% over most of the measured \((p,p_T)\) phase space, indicating a largely bin-to-bin correlated uncertainty. This behavior reflects the dominant contribution from the model dependence of the inelastic-event normalization, while the model-to-model variations of the corrections applied to the antiproton yields are comparatively small.
The \(S^{\mathrm{Z}}\) contribution is relevant in several momentum intervals at low
\(\pt\) and becomes the dominant contribution in the highest-\(\pt\)
bins. This behavior may be related to the larger discrepancies between
the data and the interaction models observed at high transverse
momentum.

The total relative systematic uncertainty $S^T=\sqrt{(S^{\mathrm{PID}})^2+(\max[S^{\mathrm{MC}},S^{\mathrm{Z}}])^2}$ is typically below
approximately \(10\%\), but increases near the boundaries of the
measured phase space.

\begin{figure}[htb]
    \centering

    \includegraphics[width=0.9\linewidth,page=1]{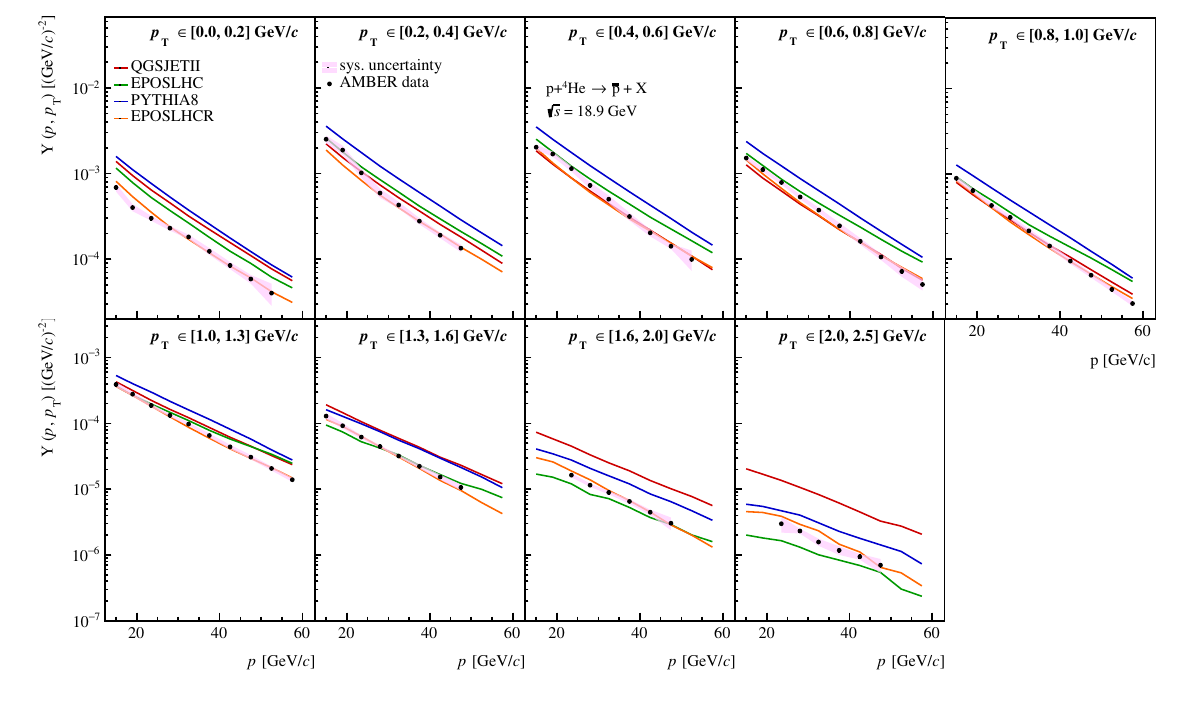}
    \caption{
    Double-differential antiproton yields in p\,--$^4$He collisions at 190~GeV/$c$ (points), as a function of laboratory momentum, in bins of transverse momentum. The statistical error is usually smaller than the point size; the systematic uncertainty is represented with the colored shaded band. Solid lines, generator-level predictions from \textsc{PYTHIA~8.315}~\cite{Bierlich:2022pfr}, \textsc{Epos-LHC}~\cite{PhysRevC.92.034906}, \textsc{Epos-LHC-R}~\cite{Pierog:2023OB}, and \textsc{QGSJETII-04}~\cite{PhysRevD.83.014018}.
    }
    \label{fig:genComp_p}
\end{figure}

The measured double-differential prompt antiproton production yield in
p\,--$^4$He collisions at a beam momentum of 190~GeV/$c$ is shown in
\cref{fig:genComp_p} and provided as \cref{tab:pm_yield} in the SM~\cite{supp}. The spectra are presented as functions of the
laboratory momentum, over the range \(13<p<60\)~\GeVc, in intervals of
transverse momentum covering \(0<\pt<2.5\)~\GeVc. Statistical
uncertainties are smaller than the marker size throughout most of the
measured phase space, while the shaded bands represent the total
systematic uncertainties. Data points with relative systematic
uncertainties exceeding \(30\%\) are not reported.

The corresponding absolute production cross section can be obtained from
the measured yield, multiplying by the total inelastic p--$^4$He cross section at
\(\sqrt{s}=18.9\)~GeV, available for example  in Ref.~\cite{PhysRevD.23.1895}.

The measured yields are compared with generator-level predictions from
\textsc{Epos-LHC}~\cite{PhysRevC.92.034906},
\textsc{Pythia~8.315}~\cite{Bierlich:2022pfr},
\textsc{QGSJETII-04}~\cite{PhysRevD.83.014018},
 and
\textsc{Epos-LHC-R}~\cite{Pierog:2023OB}. Substantial differences
are observed among the models, and none of them seems to  provide a satisfactory
description of the data over the entire measured phase space. Among the
considered generators, \textsc{Epos-LHC-R} gives the closest overall
description of the measurement. The ratio of the measured yields to the
\textsc{Epos-LHC-R} predictions is shown in
\cref{fig:data_eposlhcr_ratio} of the SM~\cite{supp}.

\textit{Conclusions ---}
AMBER has measured the double-differential antiproton  yield
in p\,--$^4$He collisions at a proton beam momentum of 190~\GeVc,
corresponding to \(\sqrt{s}=18.9\)~GeV.
The measured yields reveal substantial differences among the considered
hadronic-interaction models. The \textsc{Epos-LHC-R}~\cite{Pierog:2023OB} tuning of  \textsc{Epos-LHC} model appears the closest to the measurements over the whole $(p, p_\textrm{T})$ phase space.
 These results provide new constraints on
antiproton production in p--$^4$He interactions at
\(\sqrt{s}=18.9\)~GeV in a kinematic region not covered by previous
high-energy measurements.

\section*{Acknowledgments}
We gratefully acknowledge the support of CERN management and staff, as well as the skill and dedication of the technicians at our collaborating institutes. This work was made possible by the financial support of our funding agencies.

We acknowledge support from JSPS KAKENHI under Grant Numbers JP23H01179 and JP23K25875, Japan; the German Federal Ministry of Research, Technology and Space (BMFTR) within the ErUM framework (Collaborative Research Project 05P2024) under grant numbers 05P24PD1, 05P24RG1, 05P24VF1, 05P24UM2,  05P24WO1, 05P26PDA; 
M. H. was supported by the Deutsche Forschungsgemeinschaft (DFG, German Research Foundation) under Germany’s Excellence Strategy – Cluster of Excellence “Color meets Flavor” EXC 3107 – Project-ID 53376636; Czech MEYS under Grants LM2023040, CZ.02.01.01/00/22\_008/0004632 (``FORTE''), CZ.02.01.01/00/22\_010/00013392; Charles University under Grant PRIMUS/22/SCI/017, Czech Republic; the UK STFC under Grant Numbers ST/Y000285/1 and ST/X006573/1, United Kingdom; the Polish Ministry of Science and Higher Education under Project No.~2025/WK/03, Poland;  and the National Science Foundation PHY-2012114 and PHY-2412703,  USA.
The contribution of the University of Tartu was supported by the Estonian Research Council under Grant Numbers RVTT3 and TARISTU24-TK10.
This work was partially funded by Portugal national funds through FCT -- Fundação para a Ciência e a Tecnologia, I.P., under projects UID/50025/2025, UID/PRR/50025/2025, and UID/PRR2/50025/2025, and through the Associate Laboratory I3N under LA/P/0037/2020.











\ifcernpreprint
    \bibliographystyle{unsrt}
\fi
\bibliography{references.bib} 

\onecolumngrid

\twocolumngrid

\ifcernpreprint
\clearpage
\appendix
\section{The AMBER Collaboration}
    \noindent F.~Afzal$^{2}$,
J.~Agarwala$^{32,35}$,
G.~Alexeev$^{44}$,
M.~Alexeev$^{30,31}$,
C.~Alice$^{30,31}$,
A.~Amoroso$^{30,31}$,
V.~Andrieux$^{21}$,
K.~Augsten$^{26}$,
C.~D.~R.~Azevedo$^{1}$,
B.~Badelek$^{39}$
% ...

\subsection*{Affiliation notes}
$^*$ corresponding author.\\
$^i$ now at Universit\"{a}t Freiburg, 79104 Freiburg, Germany.\\
$^{ii}$ decesead.

\subsection*{Collaboration Institutes}
\noindent
\begin{enumerate}[nosep]
\item University of Aveiro, 3810-193 Aveiro, Portugal
\item Institute of Experimental Physics I, Ruhr University Bochum, 44801 Bochum, Germany
\item INFN Sezione di Bologna, 40127 Bologna, Italy
\item Università di Bologna, 40127 Bologna, Italy
\item Helmholtz-Institut für Strahlen- und Kernphysik, Universität Bonn, 53111 Bonn, Germany
\item Matrivani Institute of Experimental Research and Education, 700-030 Calcutta, India
\item University of Virginia, 22903 Charlottesville, VA, USA
\item Chubu University, 487-8501 Chubu, Japan
\item University of Cordoba, 14001 Cordoba, Spain
\item STFC Daresbury Laboratory, WA4 4AD Daresbury, UK
\item Universität Freiburg, 79104 Freiburg, Germany
\item Technische Universität München, 85748 Garching, Germany
\item European Organization for Nuclear Research (CERN), CH-1211 Geneva, Switzerland
\item University of Giessen, 35392 Giessen, Germany
\item University of Glasgow, G12 8QQ Glasgow, UK
\item LIP Lisbon, 1649-003 Lisbon, Portugal
\item Jožef Stefan Institute, 1000 Ljubljana, Slovenia
\item Jožef Stefan International Postgraduate School, 1000 Ljubljana, Slovenia
\item Faculty of Mathematics and Physics, University of Ljubljana, 1000 Ljubljana, Slovenia
\item LANL Los Alamos, 87545 Los Alamos, NM, USA
\item University of Mainz, 55099 Mainz, Germany
\item Helmholtz Institute Mainz, 55099 Mainz, Germany
\item Miyazaki University, 889-2192 Miyazaki, Japan
\item European Space Agency, 2201 AZ Noordwijk, The Netherlands
\item Charles University, 12116 Prague, Czech Republic
\item Czech Technical University, 16636 Prague, Czech Republic
\item Center for Frontiers in Nuclear Science, Department of Physics and Astronomy, Stony Brook University, 11794 Stony Brook, NY, USA
\item University of Tartu, Institute of Physics, 50411 Tartu, Estonia
\item Tel Aviv University, 69978 Tel Aviv, Israel
\item Università di Torino, 10125 Torino, Italy
\item INFN Sezione di Torino, 10125 Torino, Italy
\item Università di Trento, 38123 Trento, Italy
\item INFN TIFPA, 38123 Trento, Italy
\item Università di Trieste, 34127 Trieste, Italy
\item INFN Sezione di Trieste, 34127 Trieste, Italy
\item Abdus Salam ICTP, 34151 Trieste, Italy
\item Università del Piemonte Orientale, 13100 Vercelli, Italy
\item NCBJ Warsaw, 02-093 Warsaw, Poland
\item University of Warsaw, 02-093 Warsaw, Poland
\item Warsaw University of Technology, 00-665 Warsaw, Poland
\item Yamagata University, 990-8560 Yamagata, Japan
\item Alikhanyan National Science Laboratory, 0036 Yerevan, Armenia
\item School of Physics, Engineering and Technology, University of York, YO10 5DD York, UK
\item Affiliated with an international laboratory covered by a cooperation agreement with CERN
\item Affiliated with an institute formerly covered by a cooperation agreement with CERN
\end{enumerate}
\fi

\end{document}


\title{Measurement of the antiproton yields from 190~GeV/\textit{c} proton collisions in a liquid $^4$He target  with the AMBER experiment
SUPPLEMENTAL MATERIAL}
\author{ (AMBER Collaboration)\\to be submitted to PRL}
\maketitle

\newpage

\section{Numerical values}
\begin{longtable}{c|c|c}
\caption{Antiproton yields from 190 GeV/\textit{c} protons on $^4$He, in the considered kinematic phase space.}\label{tab:pm_yield}\\
\hline
Momentum & Transverse momentum & Yield $\pm$ stat unc $\pm$ sys unc \\
{}[GeV/\textit{c}] & [GeV/\textit{c}] & [(GeV/\textit{c})$^{-2}$]\\
\hline
\endfirsthead
\hline
Momentum & Transverse momentum  & Yield  $\pm$ stat unc $\pm$ sys unc\\
{}[GeV/\textit{c}] & [GeV/\textit{c}] & [(GeV/\textit{c})$^{-2}$]\\
\hline
\endhead
~$13.0 - 17.0$~ & ~$0.00 - 0.20$ & ~$( 6.862\pm0.020\pm0.714 ) \times 10^{-4}$~ \\
~$17.0 - 21.0$~ & ~$0.00 - 0.20$ & ~$( 3.996\pm0.015\pm0.371 ) \times 10^{-4}$~ \\
~$21.0 - 26.0$~ & ~$0.00 - 0.20$ & ~$( 2.995\pm0.011\pm0.194 ) \times 10^{-4}$~ \\
~$26.0 - 30.0$~ & ~$0.00 - 0.20$ & ~$( 2.296\pm0.011\pm0.144 ) \times 10^{-4}$~ \\
~$30.0 - 35.0$~ & ~$0.00 - 0.20$ & ~$( 1.814\pm0.009\pm0.111 ) \times 10^{-4}$~ \\
~$35.0 - 40.0$~ & ~$0.00 - 0.20$ & ~$( 1.232\pm0.007\pm0.113 ) \times 10^{-4}$~ \\
~$40.0 - 45.0$~ & ~$0.00 - 0.20$ & ~$( 8.419\pm0.058\pm0.792 ) \times 10^{-5}$~ \\
~$45.0 - 50.0$~ & ~$0.00 - 0.20$ & ~$( 5.842\pm0.047\pm0.674 ) \times 10^{-5}$~ \\
~$50.0 - 55.0$~ & ~$0.00 - 0.20$ & ~$( 3.995\pm0.039\pm1.151 ) \times 10^{-5}$~ \\
\hline
~$13.0 - 17.0$~ & ~$0.20 - 0.40$ & ~$( 2.516\pm0.004\pm0.257 ) \times 10^{-3}$~ \\
~$17.0 - 21.0$~ & ~$0.20 - 0.40$ & ~$( 1.878\pm0.004\pm0.235 ) \times 10^{-3}$~ \\
~$21.0 - 26.0$~ & ~$0.20 - 0.40$ & ~$( 1.017\pm0.002\pm0.126 ) \times 10^{-3}$~ \\
~$26.0 - 30.0$~ & ~$0.20 - 0.40$ & ~$( 5.910\pm0.018\pm0.732 ) \times 10^{-4}$~ \\
~$30.0 - 35.0$~ & ~$0.20 - 0.40$ & ~$( 4.282\pm0.014\pm0.374 ) \times 10^{-4}$~ \\
~$35.0 - 40.0$~ & ~$0.20 - 0.40$ & ~$( 2.773\pm0.011\pm0.230 ) \times 10^{-4}$~ \\
~$40.0 - 45.0$~ & ~$0.20 - 0.40$ & ~$( 1.898\pm0.009\pm0.142 ) \times 10^{-4}$~ \\
~$45.0 - 50.0$~ & ~$0.20 - 0.40$ & ~$( 1.340\pm0.007\pm0.135 ) \times 10^{-4}$~ \\
\hline
~$13.0 - 17.0$~ & ~$0.40 - 0.60$ & ~$( 2.029\pm0.003\pm0.138 ) \times 10^{-3}$~ \\
~$17.0 - 21.0$~ & ~$0.40 - 0.60$ & ~$( 1.688\pm0.003\pm0.119 ) \times 10^{-3}$~ \\
~$21.0 - 26.0$~ & ~$0.40 - 0.60$ & ~$( 1.140\pm0.002\pm0.082 ) \times 10^{-3}$~ \\
~$26.0 - 30.0$~ & ~$0.40 - 0.60$ & ~$( 7.264\pm0.021\pm0.629 ) \times 10^{-4}$~ \\
~$30.0 - 35.0$~ & ~$0.40 - 0.60$ & ~$( 5.005\pm0.015\pm0.514 ) \times 10^{-4}$~ \\
~$35.0 - 40.0$~ & ~$0.40 - 0.60$ & ~$( 3.142\pm0.012\pm0.330 ) \times 10^{-4}$~ \\
~$40.0 - 45.0$~ & ~$0.40 - 0.60$ & ~$( 2.025\pm0.009\pm0.187 ) \times 10^{-4}$~ \\
~$45.0 - 50.0$~ & ~$0.40 - 0.60$ & ~$( 1.411\pm0.008\pm0.096 ) \times 10^{-4}$~ \\
~$50.0 - 55.0$~ & ~$0.40 - 0.60$ & ~$( 9.906\pm0.064\pm2.656 ) \times 10^{-5}$~ \\
\hline
~$13.0 - 17.0$~ & ~$0.60 - 0.80$ & ~$( 1.516\pm0.003\pm0.095 ) \times 10^{-3}$~ \\
~$17.0 - 21.0$~ & ~$0.60 - 0.80$ & ~$( 1.108\pm0.003\pm0.066 ) \times 10^{-3}$~ \\
~$21.0 - 26.0$~ & ~$0.60 - 0.80$ & ~$( 7.861\pm0.020\pm0.429 ) \times 10^{-4}$~ \\
~$26.0 - 30.0$~ & ~$0.60 - 0.80$ & ~$( 5.317\pm0.018\pm0.323 ) \times 10^{-4}$~ \\
~$30.0 - 35.0$~ & ~$0.60 - 0.80$ & ~$( 3.732\pm0.013\pm0.240 ) \times 10^{-4}$~ \\
~$35.0 - 40.0$~ & ~$0.60 - 0.80$ & ~$( 2.444\pm0.011\pm0.195 ) \times 10^{-4}$~ \\
~$40.0 - 45.0$~ & ~$0.60 - 0.80$ & ~$( 1.612\pm0.008\pm0.141 ) \times 10^{-4}$~ \\
~$45.0 - 50.0$~ & ~$0.60 - 0.80$ & ~$( 1.058\pm0.007\pm0.084 ) \times 10^{-4}$~ \\
~$50.0 - 55.0$~ & ~$0.60 - 0.80$ & ~$( 7.156\pm0.053\pm0.951 ) \times 10^{-5}$~ \\
~$55.0 - 60.0$~ & ~$0.60 - 0.80$ & ~$( 5.042\pm0.045\pm0.754 ) \times 10^{-5}$~ \\
\hline
~$13.0 - 17.0$~ & ~$0.80 - 1.00$ & ~$( 8.899\pm0.021\pm0.636 ) \times 10^{-4}$~ \\
~$17.0 - 21.0$~ & ~$0.80 - 1.00$ & ~$( 6.364\pm0.019\pm0.428 ) \times 10^{-4}$~ \\
~$21.0 - 26.0$~ & ~$0.80 - 1.00$ & ~$( 4.275\pm0.014\pm0.249 ) \times 10^{-4}$~ \\
~$26.0 - 30.0$~ & ~$0.80 - 1.00$ & ~$( 3.098\pm0.014\pm0.164 ) \times 10^{-4}$~ \\
~$30.0 - 35.0$~ & ~$0.80 - 1.00$ & ~$( 2.152\pm0.010\pm0.129 ) \times 10^{-4}$~ \\
~$35.0 - 40.0$~ & ~$0.80 - 1.00$ & ~$( 1.430\pm0.008\pm0.098 ) \times 10^{-4}$~ \\
~$40.0 - 45.0$~ & ~$0.80 - 1.00$ & ~$( 9.511\pm0.063\pm0.690 ) \times 10^{-5}$~ \\
~$45.0 - 50.0$~ & ~$0.80 - 1.00$ & ~$( 6.495\pm0.051\pm0.422 ) \times 10^{-5}$~ \\
~$50.0 - 55.0$~ & ~$0.80 - 1.00$ & ~$( 4.437\pm0.041\pm0.277 ) \times 10^{-5}$~ \\
~$55.0 - 60.0$~ & ~$0.80 - 1.00$ & ~$( 3.023\pm0.034\pm0.195 ) \times 10^{-5}$~ \\
\hline
~$13.0 - 17.0$~ & ~$1.00 - 1.30$ & ~$( 3.896\pm0.011\pm0.348 ) \times 10^{-4}$~ \\
~$17.0 - 21.0$~ & ~$1.00 - 1.30$ & ~$( 2.775\pm0.010\pm0.209 ) \times 10^{-4}$~ \\
~$21.0 - 26.0$~ & ~$1.00 - 1.30$ & ~$( 1.869\pm0.007\pm0.111 ) \times 10^{-4}$~ \\
~$26.0 - 30.0$~ & ~$1.00 - 1.30$ & ~$( 1.323\pm0.007\pm0.070 ) \times 10^{-4}$~ \\
~$30.0 - 35.0$~ & ~$1.00 - 1.30$ & ~$( 9.752\pm0.053\pm0.527 ) \times 10^{-5}$~ \\
~$35.0 - 40.0$~ & ~$1.00 - 1.30$ & ~$( 6.538\pm0.043\pm0.460 ) \times 10^{-5}$~ \\
~$40.0 - 45.0$~ & ~$1.00 - 1.30$ & ~$( 4.396\pm0.034\pm0.329 ) \times 10^{-5}$~ \\
~$45.0 - 50.0$~ & ~$1.00 - 1.30$ & ~$( 3.069\pm0.029\pm0.228 ) \times 10^{-5}$~ \\
~$50.0 - 55.0$~ & ~$1.00 - 1.30$ & ~$( 2.064\pm0.023\pm0.146 ) \times 10^{-5}$~ \\
~$55.0 - 60.0$~ & ~$1.00 - 1.30$ & ~$( 1.392\pm0.018\pm0.103 ) \times 10^{-5}$~ \\
\hline
~$13.0 - 17.0$~ & ~$1.30 - 1.60$ & ~$( 1.290\pm0.007\pm0.141 ) \times 10^{-4}$~ \\
~$17.0 - 21.0$~ & ~$1.30 - 1.60$ & ~$( 9.191\pm0.054\pm0.835 ) \times 10^{-5}$~ \\
~$21.0 - 26.0$~ & ~$1.30 - 1.60$ & ~$( 6.184\pm0.040\pm0.377 ) \times 10^{-5}$~ \\
~$26.0 - 30.0$~ & ~$1.30 - 1.60$ & ~$( 4.446\pm0.038\pm0.210 ) \times 10^{-5}$~ \\
~$30.0 - 35.0$~ & ~$1.30 - 1.60$ & ~$( 3.190\pm0.029\pm0.148 ) \times 10^{-5}$~ \\
~$35.0 - 40.0$~ & ~$1.30 - 1.60$ & ~$( 2.227\pm0.024\pm0.173 ) \times 10^{-5}$~ \\
~$40.0 - 45.0$~ & ~$1.30 - 1.60$ & ~$( 1.530\pm0.020\pm0.140 ) \times 10^{-5}$~ \\
~$45.0 - 50.0$~ & ~$1.30 - 1.60$ & ~$( 1.064\pm0.016\pm0.111 ) \times 10^{-5}$~ \\
\hline
~$21.0 - 26.0$~ & ~$1.60 - 2.00$ & ~$( 1.634\pm0.018\pm0.121 ) \times 10^{-5}$~ \\
~$26.0 - 30.0$~ & ~$1.60 - 2.00$ & ~$( 1.150\pm0.016\pm0.065 ) \times 10^{-5}$~ \\
~$30.0 - 35.0$~ & ~$1.60 - 2.00$ & ~$( 8.906\pm0.131\pm0.570 ) \times 10^{-6}$~ \\
~$35.0 - 40.0$~ & ~$1.60 - 2.00$ & ~$( 6.518\pm0.109\pm0.517 ) \times 10^{-6}$~ \\
~$40.0 - 45.0$~ & ~$1.60 - 2.00$ & ~$( 4.463\pm0.097\pm0.420 ) \times 10^{-6}$~ \\
~$45.0 - 50.0$~ & ~$1.60 - 2.00$ & ~$( 3.042\pm0.070\pm0.668 ) \times 10^{-6}$~ \\
\hline
~$21.0 - 26.0$~ & ~$2.00 - 2.50$ & ~$( 2.984\pm0.065\pm0.795 ) \times 10^{-6}$~ \\
~$26.0 - 30.0$~ & ~$2.00 - 2.50$ & ~$( 2.318\pm0.066\pm0.195 ) \times 10^{-6}$~ \\
~$30.0 - 35.0$~ & ~$2.00 - 2.50$ & ~$( 1.575\pm0.048\pm0.194 ) \times 10^{-6}$~ \\
~$35.0 - 40.0$~ & ~$2.00 - 2.50$ & ~$( 1.177\pm0.037\pm0.174 ) \times 10^{-6}$~ \\
~$40.0 - 45.0$~ & ~$2.00 - 2.50$ & ~$( 9.426\pm0.421\pm0.948 ) \times 10^{-7}$~ \\
~$45.0 - 50.0$~ & ~$2.00 - 2.50$ & ~$( 7.016\pm0.336\pm1.681 ) \times 10^{-7}$~ \\
\hline

\end{longtable}

\newpage
\section{RICH identification probabilities}

\begin{figure}[hp]
    \centering
    \includegraphics[width=1\linewidth]{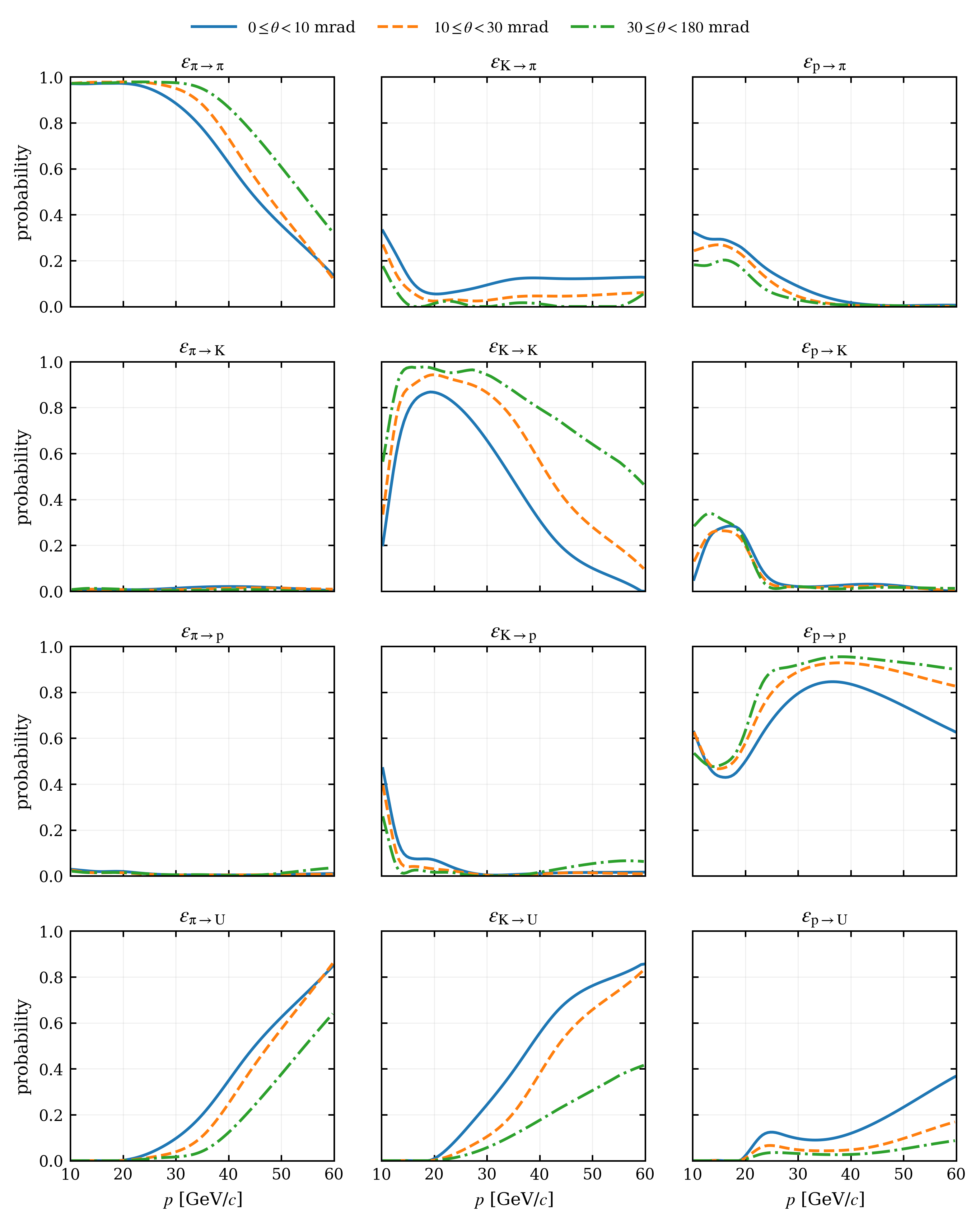}
    \caption{RICH PID efficiency matrices extracted from the data. The continuous curves are the result of a spline fit to the extracted data points. Each plot shows the momentum dependence of an identification probability $\varepsilon_{\alpha \rightarrow \beta}$, $\alpha$=($\pi$,\,K,\,p), $\beta$=($\pi$,\,K,\,p,\,U). In each plot, the three curves (continuous, dashed, and dot-dashed) correspond to three different intervals of the track angle measured at the RICH detector. }
    \label{fig:rich_eff}
\end{figure}

The momentum dependence of the RICH response, shown in \cref{fig:rich_eff}, reflects the interplay between the Cherenkov thresholds, the separation of the expected ring radii, and the angular acceptance of the detector. Pions are identified with an efficiency close to unity at low momentum, while the corresponding efficiency gradually decreases above approximately \(25\)--\(30~\GeVc\). This loss is mainly transferred to the unknown category rather than to kaon or proton misidentification, indicating that a reduced particle-identification power at high momentum predominantly causes the degradation. The pion efficiency is systematically higher for tracks at larger polar angle.

For kaons, the identification efficiency rises rapidly above threshold and reaches values close to or above \(90\%\) over an intermediate momentum range. At larger momenta, the kaon efficiency decreases as the pion and kaon Cherenkov angles become progressively closer, with a corresponding increase in the unidentified probability. This deterioration is more pronounced for tracks in the smallest angular bin. In contrast, the largest-\(\theta\) interval retains a higher kaon efficiency up to the upper end of the considered momentum range. The main kaon misidentification contributions occur near threshold, where the separation between the competing particle hypotheses is less pronounced.

Below the proton Cherenkov threshold, proton and antiproton identification is performed in veto mode. In this region, a track is assigned to the proton hypothesis only if it is incompatible with both the pion and kaon hypotheses. At the same time, more stringent requirements are imposed on the background likelihood. The non-zero proton-identification efficiency below threshold therefore does not originate from the direct reconstruction of a proton Cherenkov ring, but from the rejection of the lighter-particle hypotheses. This explains the sizeable proton efficiency observed at low momentum, as well as the stronger dependence on the pion- and kaon-background probabilities.

Once the proton threshold is crossed, the identification progressively benefits from the direct proton Cherenkov signal and the efficiency increases to approximately \(85\%\)--\(95\%\) over the momentum region most relevant for the antiproton production measurement. At high momentum, the proton efficiency remains comparatively large, although a gradual increase of the unidentified component is visible, particularly for tracks at small polar angle. Overall, the response matrix shows that RICH provides efficient proton and antiproton identification over a broad momentum range, with residual backgrounds concentrated mainly near the Cherenkov thresholds and in regions where the particle hypotheses are less well separated. 

\newpage
\section{Tertiary and acceptance corrections}

\begin{figure}[h] 
    \centering
    \includegraphics[width=1\linewidth,page=1]{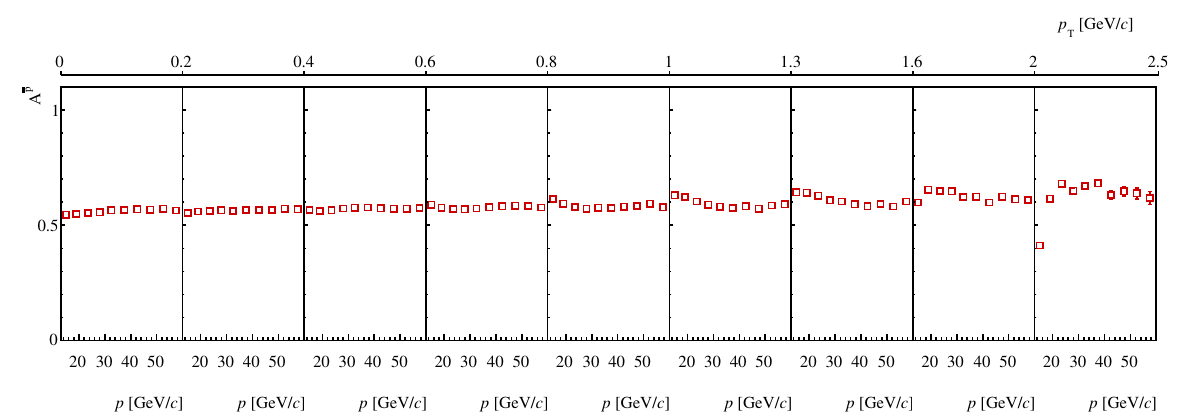}
    \caption{Acceptance correction for antiprotons generator-averaged in the different bins of $p_\textrm{T}$ and $p$.}
    \label{fig:acc}
\end{figure}
\begin{figure}[h] 
    \centering
    \includegraphics[width=1\linewidth,page=1]{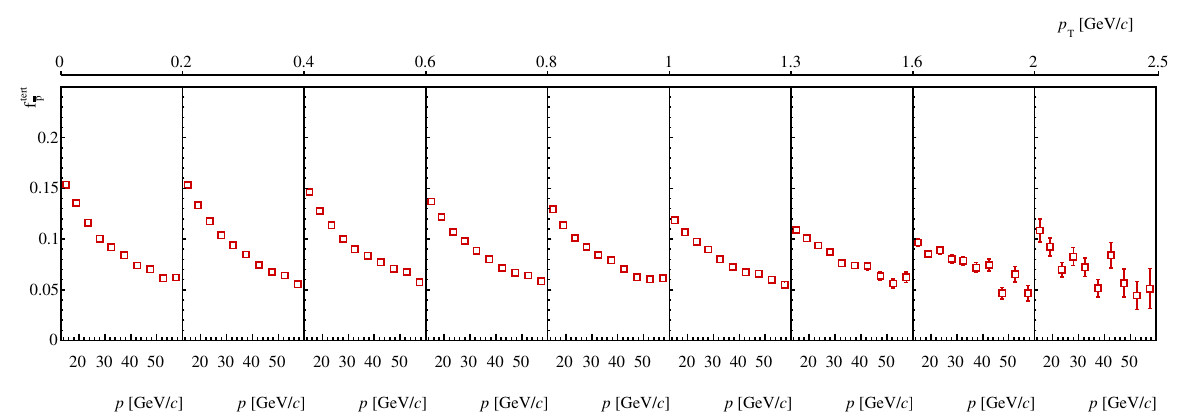}
    \caption{Tertiary correction factor for antiprotons generator-averaged in the different bins of $p_\textrm{T}$ and $p$.}
    \label{fig:tertiary}
\end{figure}

\newpage

\begin{figure}[h] 
    \centering
    \includegraphics[width=\linewidth]{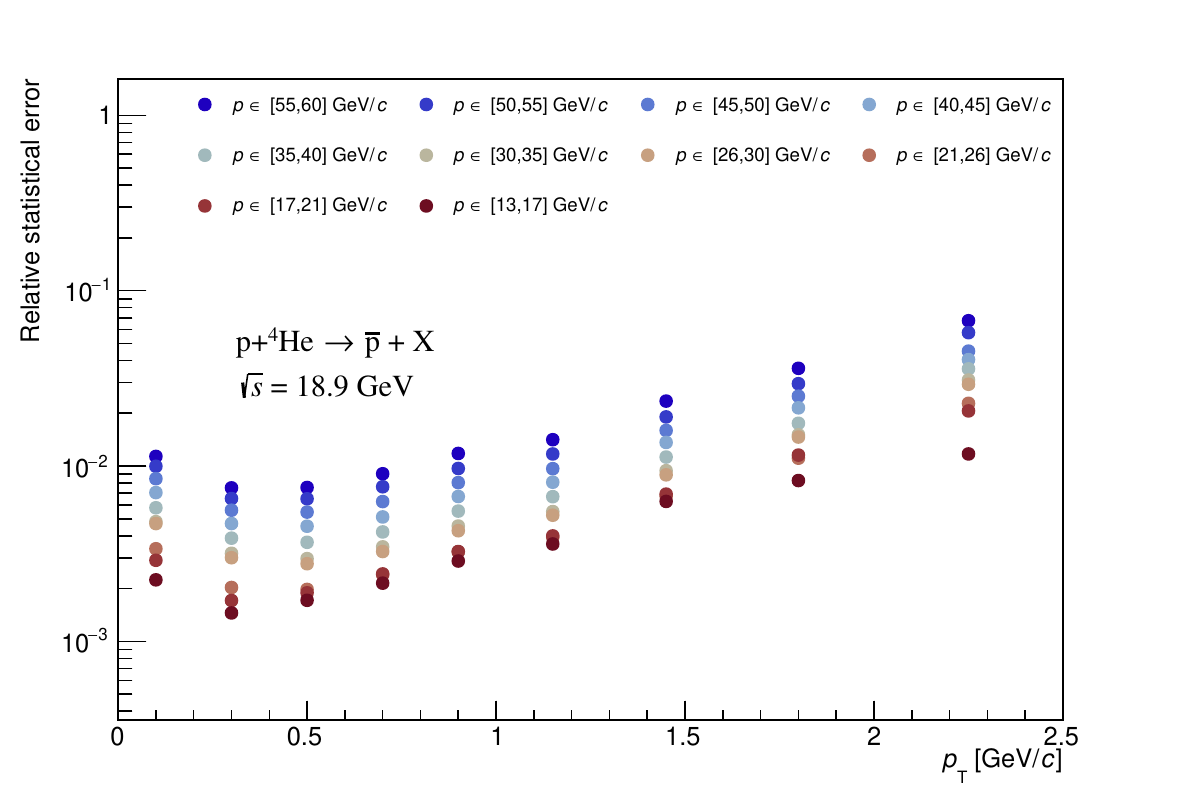}
    \caption{
Statistical uncertainties on the antiproton yields as a function of the antiproton momentum and transverse momentum.
}
    \label{fig:stat_error}
\end{figure}

\begin{figure}[p]
    \centering
    \centering
    \includegraphics[width=\linewidth,page=4]{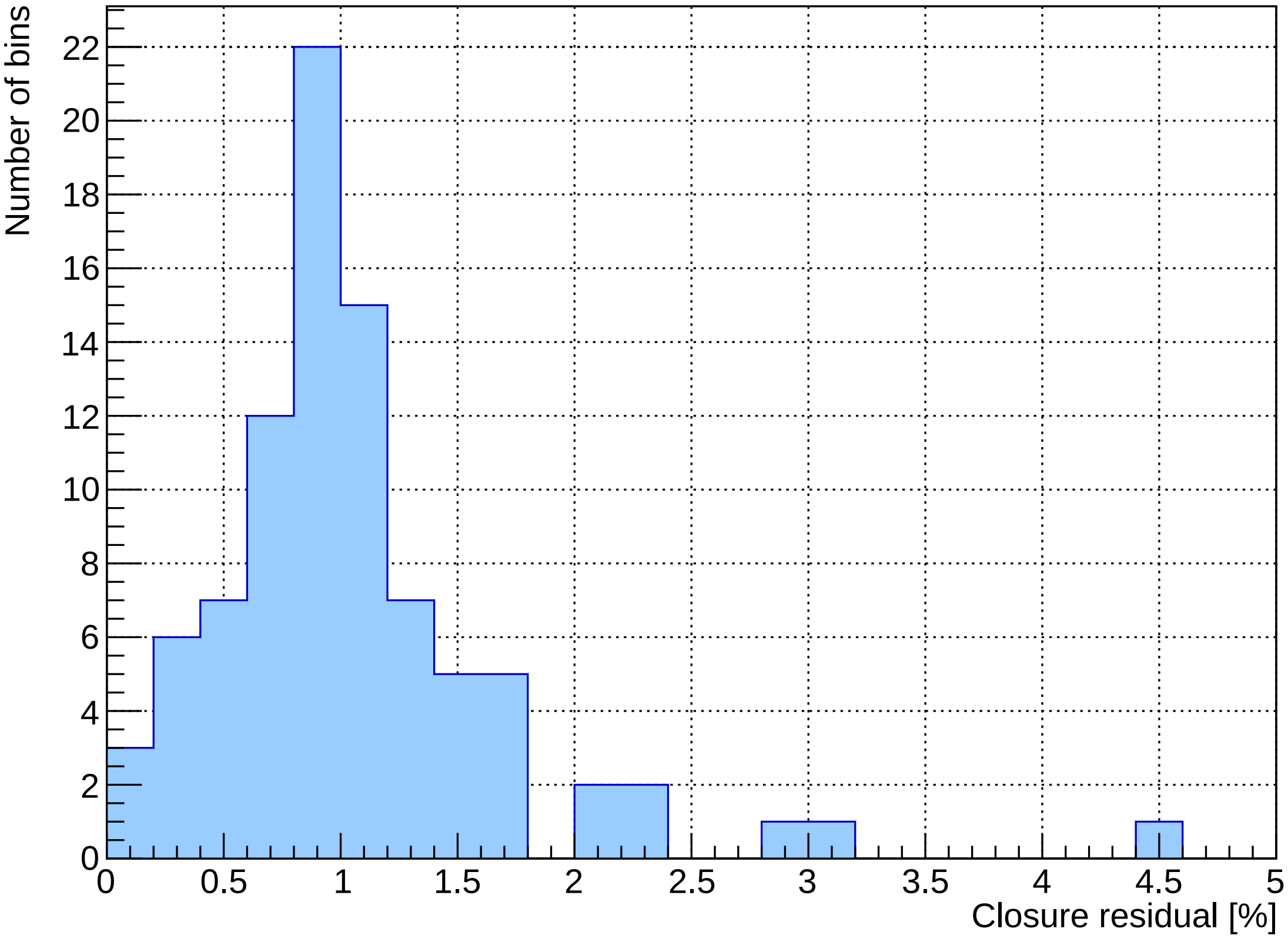}
    \caption{ 
Distribution of the absolute relative residuals from the Monte Carlo closure test. The reconstructed MC sample is treated as pseudo-data and subjected to the same correction procedure applied to experimental data. The residual is defined in each \((p,p_\mathrm{T})\) bin as the absolute relative difference between the corrected and generator-level antiproton counts. The distribution includes all bins of the measured phase space.}
\label{fig:closure}
\end{figure}

\begin{figure}[p]
    \centering
    \centering
    \includegraphics[width=\linewidth,page=3]{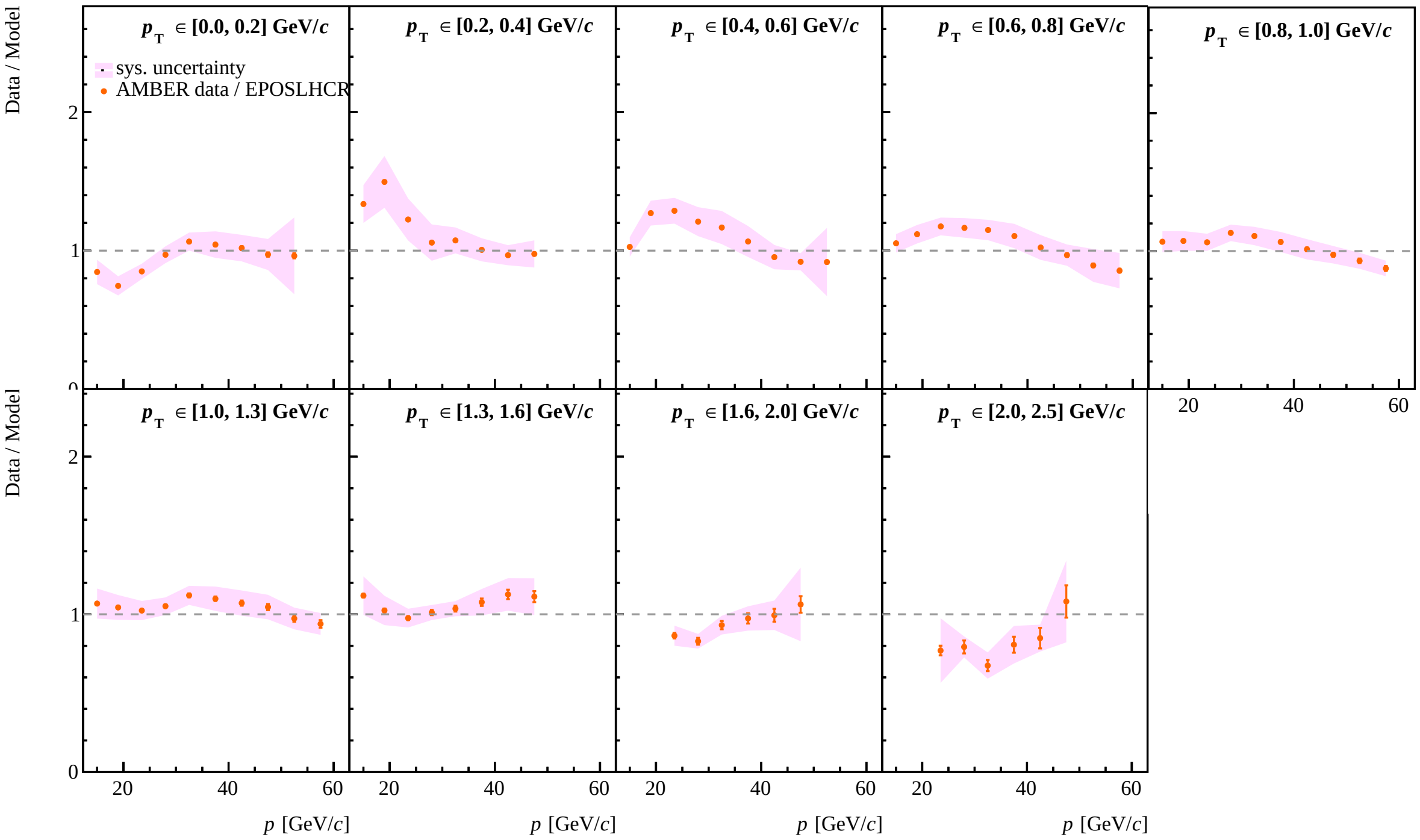}
    \caption{
Ratio of the measured AMBER antiproton production yields to the \textsc{Epos-LHC-R}~\cite{Pierog:2023OB} generator prediction, shown as a function of the antiproton laboratory momentum \(p\) in bins of transverse momentum \(p_\textsc{T}\). Points represent the ratio of data over prediction; the statistical error is represented as error bars; the colored shaded band represents the propagated systematic uncertainty; dashed horizontal lines correspond to a ratio equal to one.
}
\label{fig:data_eposlhcr_ratio}
\end{figure}